%% file: main.tex
\documentclass[sigconf]{acmart}

\usepackage{amsmath}
\usepackage{booktabs}
\usepackage{graphicx}
\usepackage{microtype}
\usepackage{xcolor}

\copyrightyear{2026}
\acmConference[ICAIF '26]{7th ACM International Conference on AI in Finance}{November 14--17, 2026}{Milan, Italy}
\acmBooktitle{7th ACM International Conference on AI in Finance (ICAIF '26), November 14--17, 2026, Milan, Italy}
\acmYear{2026}
\setcopyright{cc}
\setcctype{by}
\acmDOI{10.1145/3858063.3858809}
\acmISBN{979-8-4007-3087-0/2026/11}

\providecommand{\FitN}{29,600}
\providecommand{\TestN}{1,036}
\input{results_macros.tex}
\input{extension_macros.tex}

\begin{document}
\setlength{\emergencystretch}{2em}

\title{Same Market, Different Pixels: Can Invariance Training Repair Financial Vision Models?}
\author{Jeffrey Zhou}
\orcid{0009-0002-2337-2977}
\affiliation{%
  \institution{California Institute of Technology}
  \city{Pasadena}
  \state{California}
  \country{United States}}
\email{jzhou3@caltech.edu}

\begin{abstract}
Price charts display market data through visual choices such as colors,
backgrounds, and spacing.  We ask whether a model gives the same forecast when
the same 20-day price-and-volume history is drawn in a different style.  The
task is to predict next-week realized volatility, a measure of how much prices
fluctuate.  We evaluate \TestN{} forecasts from 37 exchange-traded funds (ETFs)
in a historical 2026 test not used to choose models.  A small image model's
mean absolute error in log volatility rises from \CanonMAE{} on its training
style to \CanonDarkMAE{} when the same data are shown in dark mode.  We train the
model on two differently styled views of each 20-day record and penalize
disagreements between their forecasts.  Across three training runs, this
reduces the average dark-mode prediction change by \DarkReduction{} while
leaving accuracy on the original style nearly unchanged.  Turning images
grayscale also helps, but less.  On charts made by other software, the gain is
smaller: the largest average prediction change across three new styles falls
from \ExternalCanonDrift{} to \ExternalRepairDrift{}.  A model using the
underlying numerical data is unaffected by chart style and achieves similar
accuracy.  Good accuracy on one chart style therefore does not guarantee
reliable forecasts on another.
\end{abstract}


\maketitle

\section{Introduction}

A price chart is not the market.  Open, high, low, close, and volume (OHLCV)
values can be drawn on a light or dark background, with green or red denoting
an up candle, using filled or hollow bodies, and at different margins or line
widths.  These choices do not change the market record, yet they can alter
nearly every pixel.  We call the software that draws those pixels a
\emph{renderer}.  Styling matters when a model reads the resulting image as
data.  CNNs trained on stock charts have predicted future returns across many
stocks \cite{jiang2023imagining}; other work studies image-based factors,
market-regime labels, and chart-pattern recognition
\cite{byun2026vision,haggett2026visual,natarajan2024generative}.

Testing on later market dates asks whether a model works on new data.  It does
not ask whether redrawing the same data with a different theme changes the
forecast.  A model might predict future volatility reasonably well yet change
its alerts when chart colors change, even though the market has not.  We can
test this by drawing each record in two styles; no new outcome labels are needed.

Prior work has shown that chart styling matters.  Jin and Kwon show that chart
characteristics affect CNN accuracy across separately generated image
configurations \cite{jin2021chart}.  Most directly, Martingale
Doppelganger-Eval measures renderer fragility for frozen vision-language models
(VLMs) using controlled shadow-market mechanisms
\cite{wang2026martingale}.  We ask a different question: when an image model
is trained from scratch, can it learn to give stable forecasts across chart
styles?  Which training method helps, and does it still help on charts made by
new software?

We study five-day realized-volatility forecasting because the target is
observable and continuous, past values help predict future values, and the
forecasts matter for risk. Every
example is rendered five ways.  Four styles vary color convention, background,
and fill; the fifth combines an unseen color palette with changed price
padding.  We train the same small CNN under canonical supervision,
discrete style augmentation, canonical-to-random paired consistency, and
randomized two-view consistency.  Fixed Sobel edges test whether discarding
color is sufficient; a compact ResNet tests architecture dependence.  Ridge,
histogram gradient boosting, and a recent-volatility baseline use numbers
from the same past OHLCV window.
When structured data are available, using them directly or pinning the chart
renderer can avoid this particular failure; our aim is to audit image models,
not to argue that images are preferable.

We compare forecasts for the same
market record drawn in different styles, measuring prediction changes and
changed alert decisions alongside accuracy. We also compare training
methods with simple grayscale processing and charts made by independent
mplfinance and Plotly software. We test on January--July 2026 data
after fixing our model and analysis choices locally in August 2026. Earlier
outcomes informed those choices, and the 2026 outcomes had already occurred
when we set the plan; this is a historical holdout test.
The benchmark uses lightweight models and needs no hosted VLM or GPU cluster.

\section{Related Work}

\subsection{Financial prediction from images}

Jiang, Kelly, and Xiu train CNNs on stock-level price charts and find return
patterns beyond standard momentum and reversal signals
\cite{jiang2023imagining}.  Subsequent work studies the pricing contribution of
chart-image factors \cite{byun2026vision} and decomposes which OHLC, volume, and
moving-average elements drive predictability \cite{guan2026understanding}.
ICAIF work uses generated candlestick images to augment pattern classifiers
\cite{natarajan2024generative}.  Haggett compares candlesticks, Gramian angular
fields, chart components, resolution, architectures, and transfer learning on
crypto regime classification \cite{haggett2026visual}.  These studies establish
that images can carry financial signal; they do not make paired forecast
stability under equivalent renders the training objective.

Jin and Kwon are closest among trained-CNN studies: they vary line, bar, color,
axis, and orientation characteristics and test their effect on directional
accuracy \cite{jin2021chart}.  Their goal is selecting a well-performing chart
configuration.  We instead hold every market window and label fixed, measure
within-example forecast drift, and test repairs plus a renderer excluded from
training.

\subsection{Invariance and renderer audits}

Deep networks can learn shortcuts that fail when an input's appearance changes
\cite{geirhos2020shortcut}.  Domain randomization addresses this by varying
irrelevant visual details during training \cite{tobin2017domain}; consistency
training also encourages similar predictions from different views of the same
example \cite{yue2019domain}.  AugMix combines image changes with consistency
training to improve robustness \cite{hendrycks2020augmix}.  Price charts make
this test unusually direct: we can draw multiple images from one numerical
market record while keeping the correct answer fixed.

Martingale Doppelganger-Eval already formalizes renderer fragility and evaluates
matched styles, prompts, and evidence edits for frozen commercial and open VLMs
\cite{wang2026martingale}.  It tests whether verbal chart interpretations use
controlled evidence; its future labels come from constructed scenarios.  We
instead train small supervised predictors of future realized volatility, measure
within-window forecast changes, and test whether training-time repairs transfer
to an independently implemented renderer.  These studies address different
questions; our contribution is the repair and its evaluation, not the first
observation that chart appearance matters.

\section{Problem and Interventions}

\subsection{Research questions and failure model}

We ask whether a useful forecaster changes its answer when the same market data
are redrawn; whether training on varied views or removing color reduces that
change without hurting accuracy; and whether a repair survives a new rendering
library and another model architecture.  Success on styles seen during training
alone cannot establish the last point.

These chart changes can happen in ordinary use. A charting library
updates its theme, an institution standardizes on dark mode, or a regional
interface reverses up/down colors, while the structured OHLCV record remains
identical.  A developer may retrain before deployment but cannot anticipate
every future chart style. The tests include large visual changes:
switching the background can change most pixels without changing the market.
The model may process the two images differently inside; what matters is that
its forecast and any alert based on it stay similar.

Two checks keep this comparison fair.  Every chart style uses the same adjusted
OHLCV data and shows every candle and volume bar.  The numerical baseline
models also use that exact data, not extra market information.  They show how
well a model can forecast without depending on chart appearance.

\subsection{Measuring and reducing style effects}

Index $i$ identifies one asset and forecast date. Its input $W_i$ contains
the previous 20 trading sessions. Each session records the open, high, low,
close, and volume. The true next-week log volatility is $y_i$.
Renderer $r_s$ draws $W_i$ in style $s$; model $f_\theta$ turns the image into
a forecast, with $\theta$ denoting its learned weights.  If $s_0$ is the
original training style, we want
\begin{equation}
  f_\theta(r_s(W_i)) \approx f_\theta(r_{s_0}(W_i))
  \quad \text{for all valid } s.
  \label{eq:invariance}
\end{equation}
In words, two drawings of the same record should give nearly the same
forecast, even if their pixels differ.  Color and
background changes retain the visible price movements and are the clearest
appearance-only changes here.  A close-only line chart is excluded because it discards
open, high, and low.  Padding and panel-layout changes retain the source data
but can change the apparent size of moves in an axis-free image; we report
their sensitivity as a harder test than color changes alone.

We call the average size of that prediction change \emph{renderer drift}.
Below, $f$ means whichever trained model we are testing:
\begin{equation}
 D_s(f)=\frac{1}{N}\sum_{i=1}^{N}
 \left|f(r_s(W_i))-f(r_{s_0}(W_i))\right|,
 \label{eq:drift}
\end{equation}
Here $N$ is the number of test records.  For each record, we subtract its
original-style forecast from its style-$s$ forecast, take the absolute value,
then average.  Zero means no change.  We also report a large-shift measure (the
95th percentile), prediction correlation, and the percentage of records whose
forecasts cross a fixed high-volatility alert threshold.  Taking absolute
values keeps upward and downward changes from canceling.

For comparison, let $\operatorname{MAE}_s$ be the average absolute error against
the same true values $y_i$ when charts use style $s$.  The difference between
the two styles' average errors cannot exceed their average paired drift:
\begin{equation}
 \left|\operatorname{MAE}_s-\operatorname{MAE}_{s_0}\right|
 \leq \frac{1}{N}\sum_i
 \left|f(r_s(W_i))-f(r_{s_0}(W_i))\right|=D_s(f).
 \label{eq:mae-bound}
\end{equation}
The reverse does not follow: two styles can have similar average error even if
many individual predictions move, because some errors improve while others
worsen.  Pairing the two forecasts for every record reveals those movements.

We scale training targets using only fitting data.  Ordinary training minimizes
$\ell(f(r_{s_0}(W)),y)$, where $\ell$ is a smooth version of absolute forecast
error and $(W,y)$ is one input and its correct target.  Style augmentation
randomly draws one of four training styles for this same task.  Paired
consistency instead adds a penalty for disagreement:
\begin{equation}
 \mathcal{L}_{\mathrm{pair}}=
 \ell(f(r_{s_0}(W)),y)+\lambda
 \left[f(r_{s_0}(W))-f(r_s(W))\right]^2.
 \label{eq:pair}
\end{equation}
The first term trains a forecast from the original style.  The squared term
penalizes a different forecast when the same $W$ is drawn in style $s$;
$\lambda$ sets its weight relative to forecast error.  We use $\lambda=0.5$
throughout, without choosing it on the 2026 test.  Our combined method draws
two distinct styles $s_1,s_2$, trains both against the same $y$, and adds the
squared difference between their forecasts.  It samples body scale uniformly
in $[0.65,1.35]$ and price padding in $[0,0.14]$.  After the experiments, we
checked the rendering code and found that pixel rounding maps that entire
body-scale interval to the same
one-pixel half-width.  Thus pixel rounding made body width constant; padding
was the only continuous variation actually seen in training.  We report the
implementation as it was run.

\section{Experimental Design}

\subsection{Why realized volatility?}

Renderer robustness could be tested on returns, regimes, or chart-pattern
labels.  We select future realized volatility for three reasons.  First, its
continuous target lets us measure forecast changes in the same units as error;
a change of 0.1 in log volatility means roughly a 10\% change in predicted
volatility.  Second, past volatility helps predict future volatility, so the
model can learn something useful.  If it performed poorly in every style,
similar forecasts across styles would not mean much.  Third, a threshold based
on the highest 20\% of training targets lets us check whether a style change
would alter a risk alert.  We do not claim this is a trading strategy.  A
repair that works for volatility might not work for return direction.

\subsection{Data, target, and test timeline}

We use publicly available daily data from Yahoo Finance
\cite{yahoo2026finance} for 37 long-lived ETFs covering U.S. size and style,
international regions, Treasury and corporate bonds, commodities, real estate,
sectors, and currencies.  Every symbol has 4,169 valid sessions from January
2010 through July 2026.  This set keeps observation windows consistent across
models.  It is not a representative sample of all assets or evidence of a
profitable strategy.

We multiply daily OHLC by the adjusted-close/close factor and transform volume
with $\log(1+V)$.  From each asset we construct weekly forecast origins with a
20-session lookback and nonoverlapping five-session target horizons.  Let
$q_{i,0}$ be the adjusted close on forecast date $i$, and $q_{i,j}$ the
adjusted close $j$ trading sessions later.  Each difference
$\log q_{i,j}-\log q_{i,j-1}$ is one day's log return.  The target is
\begin{equation}
 y_i=\log\left[\sqrt{\frac{252}{5}\sum_{j=1}^{5}
 \left(\log q_{i,j}-\log q_{i,j-1}\right)^2}\right].
 \label{eq:rv}
\end{equation}
The sum of squared returns measures movement over the next five sessions;
$252/5$ converts it to an annual scale using about 252 trading days per year.
The square root puts it in volatility units, and the outer logarithm gives the
model the target used throughout this paper.  Realized volatility is a standard
observable proxy for underlying market risk
\cite{andersen2003rv}; we additionally report quasi-likelihood loss (QLIKE),
which is robust for noisy volatility proxies \cite{patton2011qlike}.

The training set contains \FitN{} examples whose target ends before January 1,
2026.  We examined 2022--2025 results while choosing the chart styles, loss,
and number of training passes.  On August 5, 2026, we saved those choices,
the models, and three random seeds in a fixed analysis file before downloading
the already-existing 2026 outcomes.  The final
test contains \TestN{} origins from January 2 through July 20, 2026, with 28
weekly observations per asset.  No 2026 result changes the roster or
hyperparameters.

\subsection{Rendering}

Each 64$\times$64 color chart contains all 20 candles and a volume panel, with
no ticker, date, or absolute-price text.  To preserve how large a percentage
price move was, we map each open, high, low, and close price $P$ to a vertical
chart position $z(P)$ relative to the first close $C_1$:
\begin{equation}
 z(P)=\tanh\!\left(\frac{\log(P/C_1)}{0.10(1+2a)}\right),
 \label{eq:render}
\end{equation}
Here $\log(P/C_1)$ is zero at the first close and tracks relative price moves;
$0.10$ is a fixed scale, and $a$ controls how much vertical padding surrounds
the chart (0.04 in the four training styles).  The $\tanh$ function compresses
extreme values into the image range.  Increasing $a$ makes the same move look
smaller.  Because the scale is fixed across records, unlike scaling each chart
to its own minimum and maximum, larger market moves remain larger in the
image.  Volume bars use log volume scaled within each record.

\begin{figure*}[t]
  \centering
  \includegraphics[width=\textwidth]{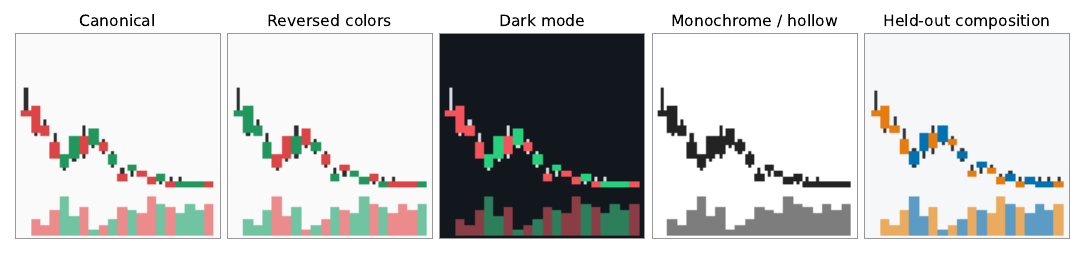}
  \caption{One 20-day market window for the SPDR S\&P 500 ETF (SPY), ending
  March 20, 2020, rendered five ways.  Style augmentation samples the first
  four; canonical-only training uses just the first.  The blue/orange version
  is a new combination.
  All panels contain identical OHLCV bars.}
  \Description{Five small candlestick charts show the same downward-trending
  market window.  Their candle positions and volume bars match, while colors,
  background, fill, and the held-out chart's price padding differ.}
  \label{fig:styles}
\end{figure*}

Figure~\ref{fig:styles} shows the paired styles.  Canonical uses green-up,
red-down candles on a light background.  Reversed swaps the regional color
semantics.  Dark changes background, foreground, and palette.  Monochrome uses
hollow-up and filled-down candles.  These four appear in discrete augmentation.
The held-out custom renderer uses blue/orange and 0.12 price padding; this
composition is never used as one of the four training styles, although its
padding lies inside the sampled range.  For a stronger later check, two
mplfinance themes and one Plotly chart independently draw the same prices at
192 pixels before one smooth resize to 64 pixels.  Their 2:1, 7:1,
and 9:1 price-to-volume layouts, thin or wide candles, and line widths lie
outside the custom training family.  All renderers omit text and receive the
same transformed OHLCV values.

\subsection{Models and baselines}

The primary TinyCNN has three 3$\times$3 convolutional stages with 16, 32, and
64 channels, group normalization \cite{wu2018groupnorm}, rectified linear units,
two max pools,
4$\times$4 adaptive pooling, and a 64-unit head.  We train it under the four
strategies above; it has 89,473 trainable parameters.  A fixed Sobel edge
detector converts color images into outlines before the same CNN, testing
whether removing color alone makes forecasts more stable.  A compact residual
network with five blocks at 24, 48,
and 96 channels, downsampling in blocks two and four, provides a
381,337-parameter check with a different model design \cite{he2016resnet}; it is evaluated
under canonical and combined randomized-consistency training.

The numerical baselines use the same past data in a different form.  We build
111 features: 20 daily values each for returns, overnight gaps, intraday
returns, high--low ranges, and standardized log volume, plus 11 summaries,
including realized volatility over 5, 10, and 20 sessions.  We fit ridge
regression on standardized features and a histogram gradient-boosting (HistGB)
regressor \cite{friedman2001greedy}.  A third baseline simply predicts future
volatility from its recent five-session value.  None of these models receives
chart pixels, so changing the chart cannot change its forecast.

Two methods that do not retrain the image model test whether simpler fixes work.
The first converts both views to grayscale, inverts dark borders, and normalizes
contrast relative to the border background.  The second learns a separate
straight-line adjustment (slope and intercept), called affine calibration,
for predictions from original and dark charts using 2022--2025 data.  Both
adjustments are fixed before the 2026 test.

All image models use AdamW with learning rate $10^{-3}$, weight decay
$10^{-4}$, batch size 128, smooth-$L_1$ loss, and ten epochs.  We report three
fixed random starting points (2026--2028) and average their predictions for headline forecast
metrics.  Training uses PyTorch \cite{paszke2019pytorch} on Apple's Metal
Performance Shaders (MPS); numeric
models use scikit-learn \cite{pedregosa2011sklearn}.  No pretrained weights,
large language model calls, paid APIs, or external accelerators are used.

\subsection{Metrics and uncertainty}

We report mean absolute error (MAE) in log volatility and QLIKE, a second
volatility-forecast error measure; lower is better for both.  Spearman
correlation asks whether the forecasts rank cases correctly.  Area under the
ROC curve (AUC) measures how well they identify cases above the training-set
80th-percentile volatility threshold.  We use that same fixed threshold to
count changed alerts after redrawing.  Style comparisons always pair forecasts
for the same asset and date.  For 95\% uncertainty intervals, we resample whole
forecast dates 2,000 times, keeping all ETFs from each date together because
their outcomes may be related.  We also check results when resampling assets;
variation across the three training runs is reported separately.

\subsection{Fixed analysis plan and implementation}

Before downloading the 2026 data, the analysis file fixed the asset set,
date boundary, target, renderer parameters, model roster, three random seeds,
optimizer, training duration, consistency weight, metrics, and resampling
method.  A SHA-256 fingerprint of that file begins \texttt{31ebf3d3cd07};
the public code repository has the full value.  The fingerprint helps identify
the exact file but does not independently prove when it was written.  The
January--July outcomes had already occurred when retrieved in August.
The download log records when data were fetched, which symbols completed, the
date range, and row count; the final run log records a fingerprint of the data
file.

All images are rendered in memory from numerical arrays, so there is no stale
image cache or filename label leakage.  Normalization statistics and the
high-volatility threshold use fitting targets only.  Forecast origins are
weekly and future five-session labels do not overlap, which makes the 28 test
dates the natural dependence unit.  Code, protocols, and result summaries are
available in the \href{https://github.com/jsz-05/same-market-different-pixels}{public companion repository}.
The experiments ran on an M4 Pro system with 24 GB of unified memory.  The
largest model has fewer than 0.4 million parameters, keeping the full
three-seed audit reproducible without a cluster or paid API.
After the main analysis, we fixed a separate plan for three charts made by
other software, two simpler fixes, and a test on stocks in the current S\&P
100.  We made those choices before scoring the added models or downloading
stock outcomes.  That stock test includes \StockN{} securities with at least
500 sessions and retrains only the original and randomized-consistency models.
It is an added check, not part of the original 2026 holdout test.

\section{Results}

\begin{figure*}[t]
  \centering
  \includegraphics[width=\textwidth]{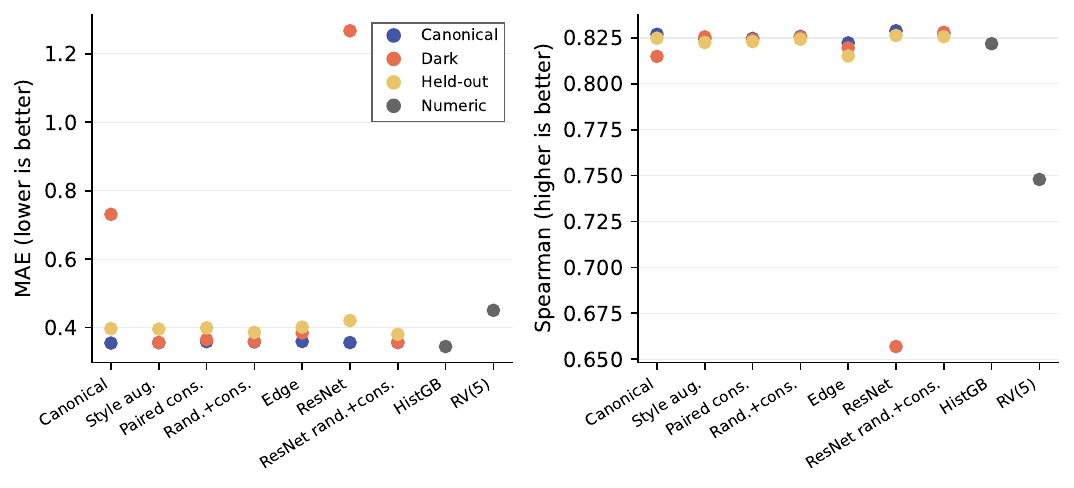}
  \caption{Forecast performance across original, dark, and new chart styles.
  Numeric models appear once because they do not use chart images.}
  \Description{Two panels compare model performance.  Most image models have
  similar low native forecast error, but the canonical CNN has much higher
  error on dark charts.  Numeric models appear once because chart style does
  not affect their inputs.}
  \label{fig:performance}
\end{figure*}

\subsection{Native forecasting and renderer shift}

Table~\ref{tab:forecast} reports forecasting on the 2026 test.  The
canonical TinyCNN obtains \CanonMAE{} MAE and \CanonSpearman{} Spearman
correlation on the chart style it saw during training (95\% interval from
resampling dates: \CanonMAECI{}).  The model therefore learned a useful
forecast before we changed its chart style.  The nonlinear numerical baseline
reaches \HistMAE{} MAE on the same underlying market windows.

\begin{figure}[t]
  \centering
  \includegraphics[width=\columnwidth]{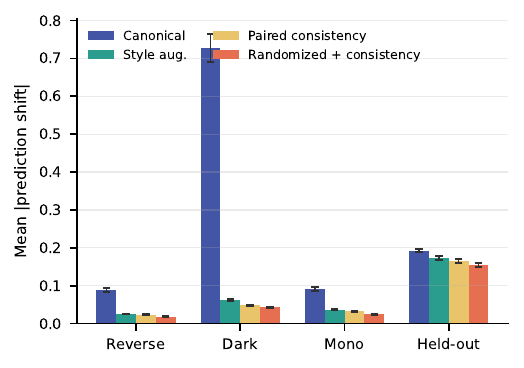}
  \caption{Average forecast change when 2026 test charts are redrawn.
  Bars average three training runs; whiskers are 95\% intervals from resampling
  dates.  Held-out is the new blue/orange style with different padding.}
  \Description{Grouped bars compare four training methods across reversed,
  dark, monochrome, and held-out styles.  The canonical CNN has by far the
  largest dark-mode drift; the repaired methods retain visible drift on the
  held-out style.}
  \label{fig:drift}
\end{figure}

Under dark rendering, the unchanged canonical model's MAE rises to
\CanonDarkMAE{}, a paired increase of \CanonDarkMAEDelta{} (95\% interval
\CanonDarkMAEDeltaCI{}), and its mean paired shift is \CanonDarkDrift{}.  Reversed colors
and monochrome are less severe but still move individual forecasts.  Figure
\ref{fig:drift} shows that native accuracy alone hides this variation: every bar
compares two predictions for the same asset, date, and label.

\input{forecast_table.tex}

\subsection{What repairs invariance?}

In the tables, ``rand.+cons.'' means training on two randomly styled views of
each record while penalizing disagreement.  Ordinary style augmentation keeps
original-style accuracy while sharply lowering drift
on the three alternate styles it samples.  Paired consistency lowers the same
drift without supervising its alternate view.  The combined randomized method
achieves \RepairMAE{} native MAE and \RepairDarkMAE{} dark MAE; its dark drift
of \RepairDarkDrift{} is \DarkReduction{} below canonical training (95\%
date-cluster interval for the absolute reduction: \DarkReductionCI{}). This
comparison pairs predictions for the same records and dates. When we resample
ETFs instead of dates, the intervals
are \CanonDarkDriftAssetCI{} before training repair and
\RepairDarkDriftAssetCI{} after it, suggesting the gap is not due to one ETF.

The combined method also gives the lowest custom held-out drift among the four TinyCNN
strategies, but the improvement is much smaller: \HeldoutDrift{}, or
\HeldoutReduction{} below canonical training (95\% interval for the absolute
reduction \HeldoutReductionCI{}).  This remaining shift is more than three
times its dark-mode drift.  The new style's padding is within the range used
in training, and pixel rounding made the sampled body widths identical.
Tests with other charting software below therefore better show what happens
beyond our own renderer.

\input{robustness_table.tex}

Table~\ref{tab:diagnostics} shows more than the average change.  The
95th percentile shows what happens among the largest changes.  The flip
rate counts forecasts that cross the fixed high-volatility alert threshold
solely because of a redraw.  Correlation shows whether rankings stay similar
even if predicted levels move.  Randomized consistency helps on all three
measures in dark mode, but the new chart combination remains harder.

\input{diagnostics_table.tex}

\begin{figure*}[t]
  \centering
  \includegraphics[width=\textwidth]{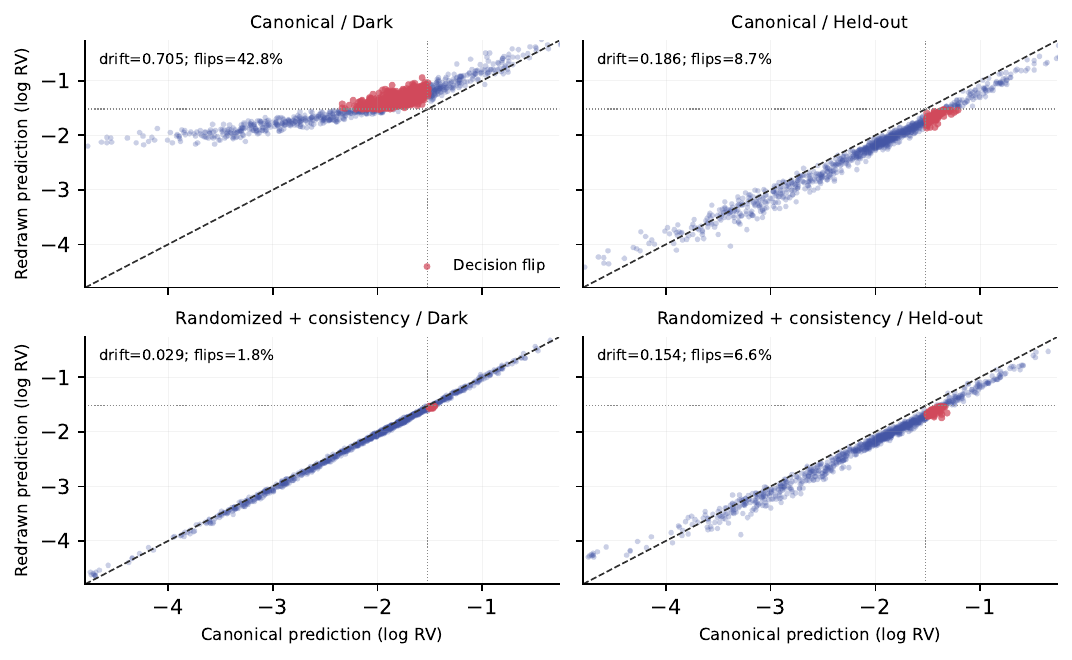}
  \caption{Forecasts averaged across three runs for identical 2026 market
  windows before (horizontal axis) and after redrawing (vertical axis).
  Red points cross the fixed high-volatility threshold; dotted lines mark that
  threshold, and the dashed diagonal marks no forecast change.}
  \Description{Four scatter panels compare predictions before and after a
  redraw.  The canonical model's dark-mode points lie far from the diagonal,
  while the repaired model's dark-mode points cluster near it.  Both models
  retain visible departures on the held-out composition; red points mark
  changed alert decisions.}
  \label{fig:scatter}
\end{figure*}

Figure~\ref{fig:scatter} shows one point for each asset and date.  A point on
the diagonal means redrawing left its forecast unchanged.  Points marked red
cross the alert threshold, so the same market data lead to a different alert.
After repair, the dark-mode points move closer to the diagonal; the new chart
combination still produces visible forecast changes.

\subsection{Architecture and representation checks}

Figure~\ref{fig:performance} separates forecasting from invariance.  The compact
ResNet is the strongest stress test: canonical training attains \ResnetMAE{}
native MAE, yet dark mode drives MAE to \ResnetDarkMAE{}, paired drift to
\ResnetDarkDrift{}, and decision flips to \ResnetDarkFlip{}.  With randomized
consistency, native and dark MAE are \ResnetRepairMAE{} and
\ResnetRepairDarkMAE{}, while drift falls to \ResnetRepairDrift{} and flips to
\ResnetRepairFlip{}.  The same qualitative dark-mode pattern appears in this
second architecture.

The fixed-edge model tests a common intuitive repair.  It cuts dark drift to
\EdgeDarkDrift{} but remains less stable than either paired training objective.
Edge conversion removes palette dependence but does not guarantee invariance to
background-dependent edge contrast, hollow bodies, or geometry.  Both paired
training objectives directly penalize forecast disagreement, and here they
reduce drift more than discarding color alone.

The numerical HistGB model is competitive with the original-style image model
and cannot react to chart colors or layout. Images may still be useful: our
charts are small, and our asset set does not test every signal studied
elsewhere \cite{jiang2023imagining}. If a chart model does
not improve on a model using the same numerical history, its sensitivity to
chart style needs another justification, such as working with image-only
archives or interfaces that combine images and other data.

\subsection{Robustness, accuracy, and seed variation}

Table~\ref{tab:extension} tests simple repairs and independent software.
Grayscale normalization cuts canonical dark drift from 0.705 to \GrayDrift{}.
Randomized consistency lowers it further to \RepairDarkEnsembleDrift{}, while
affine calibration leaves \AffineDrift{}.  On the three
external compositions, raw worst-case drift falls from \ExternalCanonDrift{} to
\ExternalRepairDrift{} (\ExternalReduction{}; calendar-week 95\% interval for
the absolute reduction \ExternalReductionCI{}).  Normalization instead gives
\ExternalCanonGrayDrift{} and \ExternalRepairGrayDrift{}, so it does not replace
training.  The most disruptive of the three external charts is chosen
separately for each method, so the selected chart need not be the same.
Although randomized-consistency training lowers the largest average drift,
alert flips for those selected charts rise from
\ExternalCanonFlip{} to \ExternalRepairFlip{}: mean invariance and threshold
stability can diverge.

The separately trained \StockN{}-stock test reproduces the dark-mode result:
drift falls from \StockCanonDrift{} to \StockRepairDrift{} (\StockReduction{}).
Because stock origins are staggered across weekdays, the calendar-week 95\%
interval for the absolute reduction is
\StockReductionCI{}.  This later check suggests the dark-mode finding is not
limited to ETFs, but it was not part of the original holdout test.  Full per-renderer and
per-seed results are retained in the artifact.

\input{extension_table.tex}

Dark-mode drift varies substantially across training runs. Across three random
starting points, original-style TinyCNN MAE varies little (mean $\pm$ standard
deviation: 0.360$\pm$0.006), while its dark-mode drift is
0.727$\pm$0.563.  Canonical ResNet is more extreme: native MAE is
0.359$\pm$0.002 but dark drift is 1.257$\pm$0.189.  After randomized
consistency, the corresponding drift standard deviations shrink to 0.005 and
0.002.  Averaging the three models' forecasts alone is not a substitute: the
original-style TinyCNN ensemble
still has 0.705 dark drift and a 42.8\% decision-flip rate.  Renderer-aware
training therefore improves both average invariance and reproducibility across
seeds.

The numerical baseline also puts the image model's performance in context.
HistGB obtains 0.345 MAE and 0.495 QLIKE versus 0.355 and 0.539 for the
native canonical TinyCNN; their AUC values are nearly identical (0.887 and
0.886), while the image model has slightly higher rank correlation. These small
metric differences do not establish a general advantage for structured
features. They do show that, on this task, renderer sensitivity is not
compensated by an obvious forecast advantage.

\subsection{Financial scale of the renderer effect}

Because the target is log annualized volatility, a forecast change has a
direct scale interpretation.  If two log forecasts differ by $d$ in absolute
value, dividing the larger volatility forecast by the smaller gives
$\exp(d)$.  For the
canonical TinyCNN ensemble, mean dark drift is \CanonDarkEnsembleDrift{} and the
95th-percentile shift is \CanonDarkPtail{}.  Those log differences correspond
to factors of about two and five, respectively; they do not imply that every
forecast changes by those factors.  Dark rendering also changes the fixed
alert decision for \CanonDarkEnsembleFlip{} of forecasts.

After randomized consistency, ensemble dark drift is
\RepairDarkEnsembleDrift{}, its 95th percentile is \RepairDarkPtail{}, and the
flip rate is \RepairDarkEnsembleFlip{}.  The held-out style remains less
stable: its 95th-percentile shift is \RepairHeldoutPtail{} and
\RepairHeldoutFlip{} of decisions flip.  High prediction correlation would not
reveal these level changes or the resulting alert changes.

The alert threshold was the fitting-set 80th percentile, fixed before the final
test; it was not selected to maximize renderer differences.  The
asset-resampling intervals reported above preserve the canonical-versus-repair
gap across the asset set.  The size of the alert changes therefore does not
rely on choosing a threshold afterward or on one volatile ETF.

\section{Discussion}

\paragraph{Test the same record in two styles.}
Good accuracy on one chart style does not tell us whether the model responds
to market data or chart decoration.  Drawing the same record twice requires no
new labels and holds the market history fixed.  We recommend reporting accuracy
on the original style, paired forecast changes, changed decisions, and at
least one chart style not used in training.

\paragraph{Training on styles and matching forecasts play different roles.}
Style augmentation teaches the model to predict from several chart appearances;
consistency training also asks it to give similar forecasts for the same
record.  Both help on dark, reversed-color, and monochrome charts.  They help
less on new charting software, so success on training styles is not enough.
When software changes, saved test records can be redrawn in the old and new
styles to check for forecast changes.

\paragraph{Not every chart change preserves information.}
Dark mode and candle color convention leave every OHLCV value intact.  A
close-only line removes the day's high and low.  A sharp price change from an
unadjusted stock split can look like a crash unless the split is identified.
We should not require a model to ignore visual differences that might reflect
real market information.

\paragraph{A deployment check.}
Before changing a production chart renderer, redraw a fixed set of OHLCV
windows in both the old and new interfaces and compare paired forecasts and
alert decisions.  During development, keep one renderer outside the training
set for this check; repeatedly tuning on it would make it another training
style.  A numerical model using the same windows can provide a useful
reference when future labels are not yet available.

\paragraph{Limitations.}
Our main 2026 test covers 37 ETFs; the 100-stock result was added later.
Neither set covers very short-term market behavior.  The stock set uses today's
S\&P 100 members, omitting companies that left the index, and stocks have
unequal data histories.  These issues matter more for investment claims than
for the chart-style check.  Volatility from daily prices is also less detailed
than volatility from intraday prices.  Three charts from other software cannot
represent every future chart style, and their remaining forecast changes rule
out a claim that the model is stable across all software.  Because our images
omit axis labels, a smaller-looking move could reflect either a real market
change or a chart with more padding, especially after reducing it to 64 pixels.
Knowing the chart settings might help a future model separate the two.
The 2026 test has only 28 weekly origins despite 1,036 asset--date examples.
Its five-day targets do not overlap, but adjacent 20-day inputs do.  Date-cluster
intervals and three seeds cannot fully capture uncertainty across dates and
new model fits.
Finally, stable forecasts do not imply a profitable trading strategy: we did
not test trading returns after costs or show that specific candle shapes cause
future volatility.

\section{Conclusion}

An image model can forecast well on later dates yet change its answer when the
same market data are redrawn.  On our historical 2026 test, training on varied
chart styles and matching forecasts across them greatly reduces this change
without hurting accuracy on the original style.  The dark-mode improvement
also appears on 100 stocks.  The improvement is smaller on charts made by
mplfinance and Plotly, and a smaller average forecast change does not always
mean fewer changed alerts.  Numerical models using the same market history do
not see chart style and provide a useful comparison.  The practical lesson is
to compare forecasts for the same record under different chart styles, not
rely on accuracy from one style alone.

\bibliographystyle{ACM-Reference-Format}
\bibliography{refs}

\end{document}

%% file: results_macros.tex
\newcommand{\CanonMAE}{0.355}
\newcommand{\CanonMAECI}{[0.324, 0.387]}
\newcommand{\CanonDarkMAE}{0.731}
\newcommand{\RepairMAE}{0.358}
\newcommand{\RepairDarkMAE}{0.360}

\newcommand{\CanonDarkDrift}{0.727}
\newcommand{\CanonDarkDriftAssetCI}{[0.589, 0.886]}
\newcommand{\CanonDarkMAEDelta}{0.376}
\newcommand{\CanonDarkMAEDeltaCI}{[0.305, 0.449]}
\newcommand{\RepairDarkDrift}{0.043}
\newcommand{\RepairDarkDriftAssetCI}{[0.038, 0.050]}
\newcommand{\DarkReduction}{94.1\%}
\newcommand{\DarkReductionCI}{[0.649, 0.721]}
\newcommand{\HeldoutDrift}{0.155}
\newcommand{\HeldoutReduction}{19.5\%}
\newcommand{\HeldoutReductionCI}{[0.034, 0.040]}
\newcommand{\EdgeDarkDrift}{0.178}
\newcommand{\CanonDarkEnsembleDrift}{0.705}
\newcommand{\CanonDarkPtail}{1.658}
\newcommand{\CanonDarkEnsembleFlip}{42.8\%}
\newcommand{\RepairDarkEnsembleDrift}{0.029}
\newcommand{\RepairDarkPtail}{0.065}
\newcommand{\RepairDarkEnsembleFlip}{1.8\%}
\newcommand{\RepairHeldoutPtail}{0.274}
\newcommand{\RepairHeldoutFlip}{6.6\%}
\newcommand{\ResnetMAE}{0.356}
\newcommand{\ResnetDarkMAE}{1.267}
\newcommand{\ResnetDarkDrift}{1.257}
\newcommand{\ResnetDarkFlip}{80.1\%}
\newcommand{\ResnetRepairMAE}{0.357}
\newcommand{\ResnetRepairDarkMAE}{0.357}
\newcommand{\ResnetRepairDrift}{0.039}
\newcommand{\ResnetRepairFlip}{1.8\%}
\newcommand{\HistMAE}{0.345}
\newcommand{\CanonSpearman}{0.827}

%% file: extension_macros.tex
\newcommand{\GrayDrift}{0.062}
\newcommand{\AffineDrift}{0.242}
\newcommand{\ExternalCanonDrift}{0.543}
\newcommand{\ExternalCanonGrayDrift}{0.527}
\newcommand{\ExternalRepairDrift}{0.347}
\newcommand{\ExternalRepairGrayDrift}{0.407}
\newcommand{\ExternalCanonFlip}{15.3\%}
\newcommand{\ExternalRepairFlip}{19.8\%}
\newcommand{\ExternalReduction}{36.1\%}
\newcommand{\ExternalReductionCI}{[0.168, 0.227]}
\newcommand{\StockCanonDrift}{0.466}
\newcommand{\StockRepairDrift}{0.017}
\newcommand{\StockReduction}{96.3\%}
\newcommand{\StockReductionCI}{[0.428, 0.470]}
\newcommand{\StockN}{100}

%% file: forecast_table.tex
\begin{table}[t]
  \centering
  \caption{2026 test results using forecasts averaged across three training
  runs. Numeric baselines use no chart image. Lower MAE/QLIKE and higher
  Spearman/AUC are better.}
  \label{tab:forecast}
  \footnotesize
  \setlength{\tabcolsep}{2.7pt}
  \begin{tabular}{llrrrr}
    \toprule
    Model & Style & MAE & QLIKE & $\rho$ & AUC \\
    \midrule
TinyCNN canonical & Canonical & 0.355 & 0.539 & 0.827 & 0.886 \\
TinyCNN canonical & Dark & 0.731 & 0.871 & 0.815 & 0.879 \\
TinyCNN canonical & Held-out & 0.397 & 0.826 & 0.825 & 0.882 \\
TinyCNN style aug. & Dark & 0.357 & 0.548 & 0.826 & 0.884 \\
TinyCNN style aug. & Held-out & 0.396 & 0.816 & 0.822 & 0.878 \\
TinyCNN rand.+cons. & Dark & 0.360 & 0.555 & 0.825 & 0.883 \\
TinyCNN rand.+cons. & Held-out & 0.386 & 0.747 & 0.824 & 0.880 \\
Edge TinyCNN & Dark & 0.385 & 0.464 & 0.820 & 0.878 \\
ResNet canonical & Dark & 1.267 & 1.733 & 0.657 & 0.821 \\
ResNet rand.+cons. & Dark & 0.357 & 0.529 & 0.828 & 0.886 \\
Numeric HistGB & Numeric & 0.345 & 0.495 & 0.822 & 0.887 \\
RV(5) persistence & Numeric & 0.450 & 1.001 & 0.748 & 0.841 \\
    \bottomrule
  \end{tabular}
\end{table}

%% file: robustness_table.tex
\begin{table}[t]
  \centering
  \caption{Mean absolute paired drift from canonical rendering, averaged over
  three seeds. Lower is better; bold marks the lowest value by style.}
  \label{tab:robust}
  \small
  \setlength{\tabcolsep}{3.0pt}
  \begin{tabular}{lrrrr}
    \toprule
    Training & Reverse & Dark & Mono & Held-out \\
    \midrule
canonical & 0.088 & 0.727 & 0.092 & 0.193 \\
style aug. & 0.025 & 0.063 & 0.036 & 0.172 \\
paired cons. & 0.023 & 0.049 & 0.032 & 0.165 \\
rand.+cons. & \textbf{0.018} & \textbf{0.043} & \textbf{0.025} & \textbf{0.155} \\
    \bottomrule
  \end{tabular}
\end{table}

%% file: diagnostics_table.tex
\begin{table}[t]
  \centering
  \caption{How much forecasts change when the same records are redrawn.
  Values use forecasts averaged across three training runs. Flip is the
  percentage crossing the fixed high-volatility alert threshold.}
  \label{tab:diagnostics}
  \small
  \setlength{\tabcolsep}{3.0pt}
  \begin{tabular}{llrrrr}
    \toprule
    Training & Style & Mean & P95 & Corr. & Flip \\
    \midrule
canonical & Dark & 0.705 & 1.658 & 0.926 & 42.8\% \\
rand.+cons. & Dark & 0.029 & 0.065 & 0.999 & 1.8\% \\
canonical & Held-out & 0.186 & 0.326 & 0.990 & 8.7\% \\
rand.+cons. & Held-out & 0.154 & 0.274 & 0.992 & 6.6\% \\
    \bottomrule
  \end{tabular}
\end{table}

%% file: extension_table.tex
\begin{table*}[t]
  \centering
  \caption{Additional tests using forecasts averaged across three training
  runs. For charts made by other software, each method's row shows its largest
  prediction change among three fixed styles. MAE uses that alternate chart;
  drift and alert flips compare it with the original view of the same records.}
  \label{tab:extension}
  \footnotesize
  \setlength{\tabcolsep}{5.0pt}
  \begin{tabular}{lllrrr}
    \toprule
    Panel & Training/repair & Renderer & MAE & Paired drift & Flip \\
    \midrule
ETF cheap repair & Canonical, raw & Dark & 0.731 & 0.705 & 42.8\% \\
 & + gray normalization & Dark & 0.359 & 0.062 & 3.0\% \\
 & + affine calibration & Dark & 0.430 & 0.242 & 7.6\% \\
 & Rand.+cons., raw & Dark & 0.360 & 0.029 & 1.8\% \\
\midrule
ETF external & Canonical, raw & Worst of 3 & 0.658 & 0.543 & 15.3\% \\
 & Canonical + gray & Worst of 3 & 0.558 & 0.527 & 14.0\% \\
 & Rand.+cons., raw & Worst of 3 & 0.493 & 0.347 & 19.8\% \\
 & Rand.+cons. + gray & Worst of 3 & 0.539 & 0.407 & 26.3\% \\
\midrule
100 stocks & Canonical, raw & Dark & 0.516 & 0.466 & 54.0\% \\
 & Rand.+cons., raw & Dark & 0.363 & 0.017 & 1.4\% \\
    \bottomrule
  \end{tabular}
\end{table*}